\documentclass[twoside,leqno,twocolumn]{article}
\usepackage[letterpaper]{geometry}
\usepackage{siamproceedings}
\usepackage[T1]{fontenc}
\usepackage{lmodern}
\usepackage{amsfonts,amssymb,mathtools}
\usepackage{booktabs,microtype,url}
\hypersetup{hidelinks,pdftitle={Deterministic Subset Sum via Space-Efficient Partial Match}}
\newcommand{\Os}{O^{*}}
\newcommand{\bits}{\{0,1\}}
\newcommand{\Zp}{\mathbb{Z}_p}

\begin{document}
\title{Deterministic Subset Sum via Space-Efficient Partial Match}
\author{Geonpyo Kim\and Chenglin Fan}
\date{}
\maketitle

\begin{abstract}
We give a deterministic algorithm for Subset Sum that runs in
$O(2^{(1/2-1/450000)n})$ time and uses $O(2^{0.24725n})$ bits of working
space, so that both exponents lie below the classical $1/2$ of Horowitz
and Sahni and $1/4$ of Schroeppel and Shamir. Taken separately, each
exponent has been improved further in recent work, including by
deterministic algorithms; to our knowledge, no earlier algorithm,
randomized or deterministic, states both improvements at once. The
algorithm uses the half-specified partial match circuits of Li and Ye,
residue filters built by a deterministic greedy cover that is replayed
rather than stored, a common shift of all residue classes chosen from
retained record counts, and an output-sensitive four-list scan with a
bounded buffer that evaluates the circuit one exact sum at a time. Every
numerical step is certified with exact rational arithmetic.
\end{abstract}

\section{Main result}\label{sec:main}
Given integers $z_1,\ldots,z_n$ and a target $T$, we seek
$c\in\bits^n$ with $c\cdot z=T$. Write $L$ for the total input length in
bits. The model is a random-access machine with bit costs: every operation
is charged by the number of bits it touches, and $\Os$ omits factors
polynomial in $n$ and $L$. All algorithms are deterministic.

\begin{theorem}\label{thm:main}
If $L=2^{o(n)}$, a deterministic algorithm finds a solution or reports
that none exists in $O(2^{(1/2-1/450000)n})$ worst-case time using
$O(2^{0.24725n})$ bits of working space.
\end{theorem}

\paragraph{Related work.}
Horowitz and Sahni~\cite{hs} solve Subset Sum in $\Os(2^{n/2})$ time and
space, and Schroeppel and Shamir~\cite{ss} in the same time with
$\Os(2^{n/4})$ space; both algorithms are deterministic, and for four
decades neither exponent was lowered. On the space side, at time exponent
$1/2$, Nederlof and W\k{e}grzycki~\cite{nw} gave a randomized algorithm
with space exponent $0.249999$, lowered to $0.246$ by Belova, Chukhin,
Kulikov and Mihajlin~\cite{bckm} and to $1/5$ in a preprint of
OpenAI~\cite{openai-ls}; Liu~\cite{liu-ls} reports a deterministic
algorithm with space exponent $0.18103$. On the time side, Chen, Jin,
Randolph and Servedio~\cite{cjrs} gained a polynomial factor over
$2^{n/2}$, Randolph and W\k{e}grzycki~\cite{rw} brought the
representation technique to worst-case inputs, and in October 2026 two
randomized algorithms broke the exponent $1/2$: a preprint of
OpenAI~\cite{openai-time} with exponent $0.49$, and Li and
Ye~\cite{li-ye} with exponent $1/2-1/450000$ through the partial match
circuits that we use here. Later preprints report randomized exponents
$0.4877$~\cite{kapila} and $0.48238$~\cite{liu-count}, and
Jain~\cite{jain} reports a deterministic exponent $0.4986298$ obtained by
derandomising the constructions of Li--Ye and OpenAI. None of the
algorithms with time exponent below $1/2$ states a space bound.
Table~\ref{tab:related} collects the stated bounds.

\paragraph{Scope of the claim.}
Theorem~\ref{thm:main} does not improve either resource as far as the
best known algorithm for that resource alone: the deterministic time
exponent of Jain~\cite{jain} and the deterministic space exponent of
Liu~\cite{liu-ls} are both smaller than ours, and our time improvement is
small. What the theorem provides is both improvements in one
deterministic algorithm. We are not aware of an earlier algorithm,
randomized or deterministic, with a stated time exponent below $1/2$ and
a stated space exponent below $1/4$: in Table~\ref{tab:related}, every
algorithm with time exponent below $1/2$ states no space bound, and every
algorithm with space exponent below $1/4$ has time exponent exactly $1/2$.
Several entries of the table are preprints that have not been peer
reviewed; we quote their bounds as stated and have not verified them. The
bounds are also stated in slightly different models: \cite{openai-ls,openai-time}
use a word RAM with polynomially bounded input bit lengths, \cite{li-ye}
and \cite{jain} count bit operations for $L=2^{o(n)}$ as we do, and
\cite{liu-ls} counts writable bits with read-only input, which is our
space measure. As in \cite{li-ye} and \cite{jain}, the constants hidden
by the circuit construction are not explicit.

\begin{table*}[t]
\centering\footnotesize
\caption{Stated worst-case bounds for Subset Sum: exponents $e$ of
$2^{en}$, polynomial factors omitted. A dash means that no space bound
is stated. Preprint entries have not been peer reviewed; their bounds
are quoted as stated.}
\label{tab:related}
\begin{tabular}{@{}lllll@{}}
\toprule
Algorithm & Time exponent & Space exponent & Deterministic & Status \\
\midrule
Horowitz--Sahni~\cite{hs} & $1/2$ & $1/2$ & yes & J.~ACM 1974 \\
Schroeppel--Shamir~\cite{ss} & $1/2$ & $1/4$ & yes & SICOMP 1981 \\
Nederlof--W\k{e}grzycki~\cite{nw} & $1/2$ & $0.249999$ & no & STOC 2021 \\
Chen--Jin--Randolph--Servedio~\cite{cjrs} & $1/2$ (factor $n^{-0.5023}$) & --- & no & arXiv 2023 \\
Belova--Chukhin--Kulikov--Mihajlin~\cite{bckm} & $1/2$ & $0.246$ & no & arXiv 2024 \\
OpenAI, low space~\cite{openai-ls} & $1/2$ & $1/5$ & no & GitHub preprint 2026 \\
OpenAI, time~\cite{openai-time} & $0.49$ & --- & no & GitHub preprint 2026 \\
Li--Ye~\cite{li-ye} & $1/2-1/450000$ & --- & no & arXiv 2026 \\
Kapila~\cite{kapila} & $0.4877$ & --- & no & Hexagon preprint 2026 \\
Liu, counting~\cite{liu-count} & $0.48238$ & --- & no & Hexagon preprint 2026 \\
Jain~\cite{jain} & $0.4986298$ & --- & yes & GitHub preprint 2026 \\
Liu, low space~\cite{liu-ls} & $1/2$ & $0.18103$ & yes & Hexagon preprint 2026 \\
This paper & $1/2-1/450000$ & $0.24725$ & yes & \\
\bottomrule
\end{tabular}
\end{table*}

\paragraph{Ingredients.}
The algorithm combines three ingredients. From Li and Ye~\cite{li-ye} we
take the exact integer circuits for half-specified partial match and
their deterministic incidence enumerators (Section~\ref{sec:circuit}); a
retuned pair of degree exponents is certified there. From
Jain~\cite{jain} we take the exterior catalogues and the residue filters
of the deterministic reduction (Section~\ref{sec:reduction}), with an
explicit replay of the greedy cover that keeps the working space at
$\Os(2^{\mu n})$ bits. Our own contribution is the exact matching
layer (Section~\ref{sec:match}): a lift of the half-specified circuit to
every support density, a common shift of all residue classes chosen from
retained record counts, and the regeneration of Section~\ref{sec:scan},
an output-sensitive four-list scan whose cost is bounded by setup plus
output and which processes every exact key with a bounded buffer, with
streaming for a key whose records exceed the buffer. The resource bounds
are assembled in Section~\ref{sec:cost}. The finite base circuit of
\cite{li-ye} may be very large; the conclusions are asymptotic.

\section{Certificate for the circuit exponents}\label{sec:circuit}

We use the half-specified partial match circuits of Li and Ye~\cite{li-ye}
as an external result and record here exactly what is imported. Let $h$ be
binary entropy and $H(u,v)=u\,h(v/u)$ for $0\le v\le u$, with $H(u,0)=H(u,u)=0$.
For $s\in[0,1]$, $\mathcal K(s)$ denotes the set of pairs
$(\ell,r)\in\mathbb R_{\ge0}^2$ for which there are exact integer circuits
$C_n$ computing the partial match matrix $P_{n,s}$ with left degree
$2^{(\ell+o(1))n}$ and right degree $2^{(r+o(1))n}$
\cite[\S3.1]{li-ye}. By \cite[Cor.~3.2]{li-ye}, for every
$(\ell,r)\in\mathcal K(1/2)$ and every fixed $\varepsilon>0$ there are such
circuits for $P_{n,1/2}$, one for each even $n$, whose row incidences and
column incidences are listed by deterministic algorithms in time
$O(2^{(\ell+\varepsilon)n})$ and $O(2^{(r+\varepsilon)n})$. The circuit
slack $\varepsilon$ is fixed once and is accounted for in
Section~\ref{sec:cost}.

\begin{theorem}[{Li--Ye \cite[Thm.~3.8 and Cor.~3.9]{li-ye}}]\label{thm:liye}
Let $a>0$ and $b$ satisfy $4a\le 1-b\le 1/2$, and put
\[
 \kappa=h(b)-H(\tfrac12,2a)-H(\tfrac12,1-b-2a).
\]
Assume $\kappa>4a$. For $a\le w\le 2a$ and $w\le\theta\le 2w$ let
\begin{align*}
 V_L(w,\theta)&=\kappa+H(1-b,w)+H(2w,\theta)-4w,\\
 V_R(w,\theta)&=b-\tfrac12+2a+H(a,w-a)+H(w,\theta-w),
\end{align*}
and $V(t)=\max_{w,\theta}\,[\,tV_L(w,\theta)+(1-t)V_R(w,\theta)\,]$ over this
range. If $(\ell,r)\in\mathbb R^2$ satisfies, for all $t\in[0,1]$,
\begin{equation}\label{eq:cor39}
 t\ell+(1-t)r\ \ge\ \min\{V(t),\ t,\ (1-t)/2\},
\end{equation}
then $(\ell,r)\in\mathcal K(1/2)$.
\end{theorem}

\begin{lemma}[Retuned degree pair]\label{lem:pair}
Let
\[
 \ell=\frac{44588392460959}{6062244750000000},\qquad
 r=\frac{20903976497226713}{42435713250000000}.
\]
Then $(\ell,r)\in\mathcal K(1/2)$. Moreover
$\xi=(1/2-\ell-r)/2=\frac{293563424429}{14145237750000000}>2.0753\cdot10^{-5}$.
\end{lemma}

\begin{proof}
\emph{Structure of the pair.} Put $\tau_-=0.331664003$,
$\tau_+=0.501406856$ and $f(t)=t\ell+(1-t)r$. Exact rational arithmetic
shows that $f$ is the line through $(\tau_-,\tau_-)$ and
$(\tau_+,(1-\tau_+)/2)$: indeed $\ell-r=-82367431/169742853$ is the slope of
that line and $r$ is its intercept. Equivalently $\tau_-=r/(1+r-\ell)$ and
$\tau_+=(1/2-r)/(1/2+\ell-r)$, so $f(\tau_-)=\tau_-$ and
$f(\tau_+)=(1-\tau_+)/2$.

\emph{Parameters.} We apply Theorem~\ref{thm:liye} with $a=0.0003844$ and
$b=1-d$, $d=0.009102826$. Then $a>0$ and $4a=0.0015376\le d\le 1/2$. The
rational enclosure described below gives
\[
 \kappa\in[0.005342301633196,\ 0.005342301633197],
\]
so $\kappa>4a$. (Both parameter choices of Table~\ref{tab:cert} also
satisfy $1-b>10a$; Theorem~\ref{thm:liye} does not require it.)

\emph{Two endpoints suffice.} For each fixed $(w,\theta)$ the map
$t\mapsto tV_L+(1-t)V_R$ is affine, so $V$ is convex on $[0,1]$. For
$t\le\tau_-$ we have $f(t)-t=t(\ell-1)+r\ge0$, since $\ell<1$ makes the
left side decreasing and it vanishes at $\tau_-$. For $t\ge\tau_+$ we have
$f(t)-(1-t)/2=t(\tfrac12+\ell-r)+r-\tfrac12\ge0$, since
$\tfrac12+\ell-r>0$ makes the left side increasing and it vanishes at
$\tau_+$. On $[\tau_-,\tau_+]$ the affine function $f$ dominates the convex
function $V$ as soon as it does so at both endpoints. Hence
\eqref{eq:cor39} follows from the two inequalities
\begin{equation}\label{eq:endpoints}
 V(\tau_-)\le\tau_-,\qquad V(\tau_+)\le(1-\tau_+)/2 .
\end{equation}

\emph{An affine majorant.} For $0<p<1$ and $0\le v\le u$, Gibbs'
inequality $h(q)\le-q\log_2p-(1-q)\log_2(1-p)$ with $q=v/u$ gives
\begin{equation}\label{eq:gibbs}
 H(u,v)\ \le\ -v\log_2p-(u-v)\log_2(1-p),
\end{equation}
with equality when $v/u=p$. Fix $t\in\{\tau_-,\tau_+\}$ and a point
$(w_0,\theta_0)$ of the open trapezoid, written as $\theta_0=w_0(1+v_0)$.
Apply \eqref{eq:gibbs} to the four entropy terms $H(d,w)$, $H(2w,\theta)$,
$H(a,w-a)$, $H(w,\theta-w)$ of $tV_L+(1-t)V_R$ with, respectively,
\[
 p_1=\frac{w_0}{d},\quad p_2=\frac{1+v_0}{2},\quad
 p_3=\frac{w_0-a}{a},\quad p_4=v_0,
\]
the densities $v/u$ of the four terms at $(w_0,\theta_0)$. Since
$a<w_0<2a$ and $w_0<\theta_0<2w_0$, all four lie in $(0,1)$. The result is
an affine function $A_t(w,\theta)$ with $A_t\ge tV_L+(1-t)V_R$ on the
trapezoid $\{a\le w\le2a,\ w\le\theta\le2w\}$, so $V(t)\le\max A_t$, and an
affine function attains its maximum over this quadrilateral at one of the
vertices $(a,a),(a,2a),(2a,2a),(2a,4a)$. The coefficients of $A_t$ are
$t$, $1-t$, $\kappa$ and the eight numbers $\log_2(1/p_i)$,
$\log_2(1/(1-p_i))$, each multiplied by a nonnegative rational; an upper
bound on $A_t$ at a vertex therefore only needs upper bounds on $\kappa$
and on these logarithms.

\emph{Numbers.} Every logarithm is enclosed in a rational interval from
the series $\ln x=2\operatorname{artanh}\frac{x-1}{x+1}$, truncated with the
explicit tail bound $\sum_{k>K}y^{2k+1}/(2k+1)\le
y^{2K+3}/((2K+3)(1-y^2))$, and all remaining operations are exact in
$\mathbb Q$ with outward rounding to multiples of $2^{-260}$; no floating
point number enters any inequality. Table~\ref{tab:cert} lists, for each
endpoint, the tangent densities and the largest of the four vertex values
of $A_t$. Both gaps in the first two rows are positive, which proves
\eqref{eq:endpoints} and hence $(\ell,r)\in\mathcal K(1/2)$. The value of
$\xi$ is exact rational arithmetic.
\end{proof}

\begin{table*}[t]
\centering\small
\caption{Endpoint certificate for Lemma~\ref{lem:pair}. Upper bounds are
rounded up, gaps are rounded down. ``Line'' is $f(t)$, equal to $\tau_-$
and $(1-\tau_+)/2$ respectively. Rows 1--2 use $a=0.0003844$,
$d=0.009102826$; rows 3--4 use $a=0.000384424$, $d=0.009102934$, for
which $\kappa\in[0.005342230982965,0.005342230982966]$.}
\label{tab:cert}
\begin{tabular}{@{}clllll@{}}
\toprule
$t$ & $w_0$ & $v_0$ & upper bound on $V(t)$ & line & gap \\
\midrule
$\tau_-$ & $0.0006766994115962$ & $0.39719534328031$ & $0.331664002660590$ & $0.331664003$ & $\ge3.394\cdot10^{-10}$ \\
$\tau_+$ & $0.0007052730883664$ & $0.33275504453111$ & $0.249296571995426$ & $0.249296572$ & $\ge4.574\cdot10^{-12}$ \\
\midrule
$\tau_-$ & $0.000676739862348877$ & $0.397195343280263$ & $0.331664002908982$ & $0.331664003$ & $\ge9.101\cdot10^{-11}$ \\
$\tau_+$ & $0.000705314420107615$ & $0.332755044531188$ & $0.249296571993203$ & $0.249296572$ & $\ge6.797\cdot10^{-12}$ \\
\bottomrule
\end{tabular}
\end{table*}

\paragraph{Tightness and the published pair.}
Evaluating $tV_L+(1-t)V_R$ at $(w_0,\theta_0)$ itself with the same
rational enclosures gives a lower bound on $V(t)$ that differs from the
upper bound of Table~\ref{tab:cert} by less than $3\cdot10^{-16}$ in each
row. The certificate is therefore tight: the true gap
$(1-\tau_+)/2-V(\tau_+)$ is about $4.57\cdot10^{-12}$ for the first
parameter choice and about $6.80\cdot10^{-12}$ for the second, and no
sharper evaluation of the same majorant can enlarge it. Li and Ye certify
their printed pair $\ell\approx0.00727587056$, $r\approx0.49268405899$,
$\xi\approx2.0035\cdot10^{-5}$, through the piecewise linear majorant of
$V$ through $V(0)$, $V(1/2)$, $V(1)$ \cite[\S4]{li-ye}; evaluating $V$ at
the two contact points directly is what admits the larger $\xi$ above.
The difference matters for Theorem~\ref{thm:main}: with
$\mu=0.21195$ and $s=0.253$ the incidence exponent of
Section~\ref{sec:cost} at $x=0$ equals $1/2-2\mu s\xi$, which is
$0.4999978513>1/2-1/450000$ for the printed pair and
$0.4999977743<1/2-1/450000$ for the retuned pair, with margin
$2\mu s\xi-1/450000>3.523\cdot10^{-9}$. A circuit slack of
$\varepsilon=10^{-9}$ per coordinate raises the exponent by at most
$2\mu s\varepsilon\le1.0725\cdot10^{-10}$ and leaves a margin above
$3.416\cdot10^{-9}$.

\paragraph{Reproducibility.}
Every step of this section is carried out by the script
\texttt{p2\_circuit\_certificate.py} of the accompanying verification
package. It uses only the Python standard library, prints the exact
rationals behind Table~\ref{tab:cert}, and exits with an error if any
certified inequality fails.

\section{Deterministic reduction}\label{sec:reduction}

Fix $\mu=0.21195$ and $\delta=0.01315$, and let $M$ be the even integer
nearest to $\mu n$; write $a=M/2$. All logarithms are binary and $h$ is
binary entropy. Every integer handled below has $O(L+\log n)$ bits, so
arithmetic on keys and residues is a polynomial factor.

\paragraph{Four blocks and the pivot.}
Choose four disjoint blocks of $M$ items each. For every block, enumerate
its $2^M$ subset sums and keep one subset (a \emph{representative}) per
distinct sum; this is its \emph{catalogue}, built in $\Os(2^M)$ time and
bits. Let $D$ be the largest catalogue size.

\begin{lemma}[Few sums]\label{lem:few}
If $D\le\lceil2^{(1-\delta)M}\rceil$, a solution is found or excluded in
$\Os(2^{(1/2-2\mu\delta)n})$ time and $\Os(2^{(1/4-\mu\delta)n})$ bits.
\end{lemma}

\begin{proof}
Split the $n-4M$ remaining items into four parts of size $\lceil(n-4M)/4\rceil$
or less and pair each part with one block. The assignments of a pair form
a list of at most $D\,2^{(n-4M)/4+1}\le2^{(1/4-\mu\delta)n+O(1)}$ sums,
each with its representative. Schroeppel--Shamir \cite{ss} enumerates the
pair sums of lists $1,2$ in increasing and of lists $3,4$ in decreasing
order with two heaps and merges the two streams, in time quadratic and
space linear in the list size up to polynomial factors. A solution
survives the replacement of each block by its representative with the
same sum, and a reported assignment is verified against $T$ directly.
\end{proof}

Otherwise fix a block of catalogue size $D$ as the \emph{pivot}. Of the
three other blocks, one is \emph{dedicated} to the $U$-side and one to the
$V$-side; the third block and all items outside the four blocks are
\emph{ordinary}. For a layer with parameter $x$ (defined below) the
$U$-side receives its dedicated block and ordinary items, $n_U=\lfloor(n-M-MCx)/2\rfloor$
exterior items in all, and the $V$-side receives the rest,
$n_V=n-M-n_U$; here $C=3+2r-2\ell<3.9705$ with the pair of
Lemma~\ref{lem:pair}. Both sides contain their dedicated block because
$3\mu+\mu C|x|<1$ on good layers. Lemma~\ref{lem:compress} describes
what the dedicated blocks' catalogues do to a solution.

\paragraph{Representing the pivot.}
For a pivot word $c\in\bits^M$ put $e_i=2c_i-1$, $Z_c=\{i:c_i=0\}$,
$z(S)=\sum_{i\in S}z_i$, and for a mask $K\subseteq[M]$ let
$w_c(K)=\sum_{i\in K}e_iz_i$. For a half $H\subseteq[M]$ with $|H|=a$,
define the \emph{split} of $c$ along $(K,H)$: let $r_i=e_i$ if
$i\in(K\cap H)\cup(\bar H\setminus K)$ and $r_i=0$ otherwise; the
$U$-part is $r_i$ on $H$ and $c_i-r_i$ on $\bar H$, the $V$-part is
$c_i-r_i$ on $H$ and $r_i$ on $\bar H$.

\begin{lemma}[Representation identities]\label{lem:ident}
For all $c,K,H$: the $U$-part and the $V$-part sum to $c$; the $U$-part
is signed on $H$ with support $K\cap H$ and binary on $\bar H$, where it
equals $1-c_i+(2c_i-1)\mathbf 1_{i\in K}$; the $V$-part is binary on $H$
and signed on $\bar H$ with support $\bar H\setminus K$; and
\begin{align*}
 w_c(K)&=z(K\triangle Z_c)-z(Z_c),\\
 U_{\mathrm{piv}}\cdot z&=w_c(K)+z(\bar H\cap Z_c),
\end{align*}
where $U_{\mathrm{piv}}$ is the $U$-part.
\end{lemma}

\begin{proof}
On $H$, $r_i\in\{e_i,0\}$ and $c_i-r_i\in\{1-c_i,c_i\}\subseteq\bits$; on
$\bar H$, $r_i=e_i$ exactly when $i\notin K$, and then $c_i-e_i=1-c_i$,
while $c_i-r_i=c_i$ when $i\in K$; both parts are therefore as described
and sum to $c$. Since $e_iz_i=z_i$ for $i\notin Z_c$ and $-z_i$ for
$i\in Z_c$, $w_c(K)=z(K\setminus Z_c)-z(K\cap Z_c)=z(K\triangle Z_c)-z(Z_c)$.
Finally $U_{\mathrm{piv}}\cdot z=\sum_{i\in K}e_iz_i+\sum_{i\in\bar H\setminus K}(1-c_i)z_i+\sum_{i\in\bar H\cap K}(c_i-e_i)z_i
=w_c(K)+\sum_{i\in\bar H}(1-c_i)z_i$, because $c_i-e_i=1-c_i$.
\end{proof}

\begin{lemma}[Good layers]\label{lem:good}
For every $c$, the values $w_c(K)$ over all $K\subseteq[M]$ are exactly
the $D$ distinct pivot sums translated by $-z(Z_c)$. Hence some layer
$k=|K|$ has at least $D/(M+1)$ distinct values of $w_c(K)$; call such
layers \emph{good} for $c$ and let $\mathcal C_k$ be the set of words for
which layer $k$ is good. All $\mathcal C_k$ are computed in $\Os(2^{2M})$
time and $\Os(2^M)$ bits.
\end{lemma}

\begin{proof}
$K\mapsto K\triangle Z_c$ is a bijection of the subsets of $[M]$, so by
Lemma~\ref{lem:ident} the multiset of values is the translate of the
subset sums; the pigeonhole principle over the $M+1$ layers gives the
good layer. For each $c$, list the pairs $(|K|,w_c(K))$ over all $K$,
sort, and count distinct values per layer.
\end{proof}

\paragraph{Quotas and the half cover.}
Fix a layer $k$ with $\mathcal C_k\ne\emptyset$ and put $x=k/M-1/2$.
Section~\ref{sec:cost} shows that $|x|\le0.0675$ on good layers for
large $n$ and fixes a density $s\in\{0.253,0.1676\}$ according to $|x|$.
Set $j_+=\lfloor sa+(k-a)/2\rfloor$ and $j_-=j_+-(k-a)$, so that
$j_\pm=a(s\pm x)+O(1)$ and $0<j_\pm<a$. A half $H$ is \emph{compatible}
with a mask $K$ of size $k$ if $|K\cap H|=j_+$; then $|\bar H\setminus K|=j_-$.
Each half is compatible with exactly $Q=\binom a{j_+}\binom a{j_-}$ masks,
and by symmetry each mask is compatible with the same number of halves,
namely a fraction $P=Q/\binom Mk$ of all halves. Entropy estimates give
$\log_2(1/P)=MJ+O(\log M)$ with $J=h(1/2+x)-(h(s+x)+h(s-x))/2$, since
$j_\pm/a$ stays in a compact subinterval of $(0,1)$ where $h$ is Lipschitz.

\begin{lemma}[Half cover]\label{lem:halfcover}
A family $\mathcal H$ of halves such that every mask of size $k$ is
compatible with a member, with $|\mathcal H|\le(1+\ln\binom Mk)/P=\Os(2^{MJ})$,
is constructed in $\Os(2^{(2+J)M})$ time and $\Os(2^M)$ bits.
\end{lemma}

\begin{proof}
Greedily add the half compatible with the most uncovered masks, with a
fixed tie rule. Since every mask is compatible with a fraction $P$ of the
halves, the average half covers a fraction $P$ of the uncovered masks, so
each step reduces their number by the factor $1-P$, and
$(1-P)^t\binom Mk<1$ for $t=(1+\ln\binom Mk)/P$. A step scans the
$\binom Ma\le2^M$ candidate halves and, for each, its $Q\le2^M$ compatible
masks against a $2^M$-bit array of uncovered masks.
\end{proof}

\paragraph{One prime for all good layers.}
Let $P_0=\lfloor D/(2(M+1))\rfloor$ and let $L'=L+\lceil\log_2M\rceil+2$,
so that every difference of two pivot sums has fewer than $L'$ bits.

\begin{lemma}[Prime]\label{lem:prime}
Among the primes in $[P_0,2P_0]$, choose $p$ minimising the number
$\mathrm{col}(p)$ of unordered pairs of distinct pivot sums that are
congruent modulo $p$. For large $n$, $\mathrm{col}(p)\le6(M+1)L'D$, and
for every layer $k$ and every $c\in\mathcal C_k$ the values $w_c(K)$,
$|K|=k$, occupy at least $p/G$ residues modulo $p$, where
$G=1+12(M+1)^2L'$. The prime is found in $\Os(2^{2M})$ time and
$\Os(2^M)$ bits.
\end{lemma}

\begin{proof}
A nonzero integer with fewer than $L'$ bits has fewer than
$L'/\log_2P_0$ prime divisors in $[P_0,2P_0]$, so
$\sum_q\mathrm{col}(q)\le\binom D2L'/\log_2P_0$ over the primes $q$ of
the interval, of which there are at least $P_0/(3\ln P_0)$ for large
$P_0$ by the prime number theorem. The minimum is therefore at most
$3\ln2\cdot\binom D2L'/P_0\le6(M+1)L'D$, using $P_0\ge D/(4(M+1))$.
Translation preserves congruences, so by Lemma~\ref{lem:good} the
$q_c\ge D/(M+1)$ distinct values of a good layer have at most
$\mathrm{col}(p)$ congruent pairs. If the residues have multiplicities
$n_\rho$, then $\sum n_\rho^2\le q_c+2\,\mathrm{col}(p)$ and
Cauchy--Schwarz gives $q_c^2\le(\#\text{residues})\sum n_\rho^2$, hence
$\#\text{residues}\ge q_c/(1+2\,\mathrm{col}(p)/q_c)\ge q_c/G\ge p/G$,
because $p\le2P_0\le D/(M+1)\le q_c$. Sieving the interval and sorting
$D$ residues per prime costs $\Os(P_0+P_0D)=\Os(2^{2M})$.
\end{proof}

\paragraph{Covering the offsets.}
For $c\in\mathcal C_k$ and $H\in\mathcal H$ let
$S_{c,H}\subseteq\Zp$ be the set of residues of $U_{\mathrm{piv}}\cdot z$
over the masks $K$ compatible with $H$, that is, of
$w_c(K)+z(\bar H\cap Z_c)$ by Lemma~\ref{lem:ident}. A
\emph{visit} is a pair $(H,b)\in\mathcal H\times\Zp$; it \emph{covers}
the pair $(c,y)\in\mathcal C_k\times\Zp$ if $b-y\in S_{c,H}$. The
intended meaning: $y$ is the residue of the $U$-exterior sum of a
solution, and $(c,y)$ covered means that some compatible mask gives the
solution a $U$-record in class $b$.

\begin{lemma}\label{lem:offsets}
For every $c\in\mathcal C_k$, $\sum_{H\in\mathcal H}|S_{c,H}|\ge p/G$.
\end{lemma}

\begin{proof}
Choose one mask $K_\rho$ of size $k$ for each of the at least $p/G$
residues $\rho$ of $w_c$ on the layer, and assign $K_\rho$ to one
compatible member of $\mathcal H$. The masks assigned to a fixed $H$ have
distinct residues of $w_c$, and the common constant $z(\bar H\cap Z_c)$
keeps them distinct in $S_{c,H}$.
\end{proof}

Visits are generated in passes: a pass runs through $\mathcal H$ in a
fixed order and, at each $H$, chooses $b\in\Zp$ maximising the number of
currently uncovered pairs covered by $(H,b)$, with a fixed tie rule,
records $(H,b)$, and marks those pairs covered. Passes repeat until no
pair is uncovered; the number of uncovered pairs is maintained exactly by
subtracting the chosen scores.

\begin{lemma}[Pass contraction]\label{lem:passes}
Each pass covers at least a $1/(G+1)$ fraction of the pairs uncovered at
its start. Hence at most $(G+1)\ln(|\mathcal C_k|p)+1$ passes occur and
the total number of visits is $F=\Os(2^{MJ})$.
\end{lemma}

\begin{proof}
Let $R_c$ be the set of offsets $y$ such that $(c,y)$ is still uncovered
at the end of the pass. At each visit to $H$ during the pass these
survivors were uncovered, so the score of the chosen $b$ is at least the
number of survivors covered by $(H,b)$, hence at least its average over
$b\in\Zp$. A survivor $(c,y)$ is covered by $(H,b)$ for exactly
$|S_{c,H}|$ values of $b$, so the average is
$p^{-1}\sum_c|R_c|\,|S_{c,H}|$. Summing over the visits of the pass and
using Lemma~\ref{lem:offsets}, the pass covers at least
$p^{-1}\sum_c|R_c|\sum_H|S_{c,H}|\ge G^{-1}\sum_c|R_c|$ pairs, that is,
at least $1/G$ times the number of survivors; so the survivors are at
most $G/(G+1)$ of the pairs uncovered at the start. After $t$ passes
fewer than $|\mathcal C_k|p\,(G/(G+1))^t$ pairs remain, which is below
one for the stated $t$. Each pass has $|\mathcal H|$ visits.
\end{proof}

\paragraph{Replaying the cover.}
The scores at a visit depend on the uncovered pairs, but storing one bit
per pair of $\mathcal C_k\times\Zp$ would need $|\mathcal C_k|p$ bits,
exponentially more than the space bound. The record of earlier choices
suffices.

\begin{lemma}[Replay]\label{lem:replay}
Given the sequence of earlier visits $(H_i,b_i)$, the scores of all
$b\in\Zp$ at the current half $H$ are computed in $\Os(2^{2M})$ time
using $\Os(2^M)$ bits. The whole offset cover of a layer therefore costs
$\Os(2^{(2+J)M})$ time and $\Os(2^M)$ bits, and its output is the list of
$F$ visits.
\end{lemma}

\begin{proof}
Allocate $p$ integer scores. For one word $c\in\mathcal C_k$ at a time
(membership is read from the arrays of Lemma~\ref{lem:good}): allocate a
length-$p$ bit vector $A_c$ of ones; for every earlier visit
$(H_i,b_i)$ enumerate the $Q$ masks compatible with $H_i$ and clear the
bit $b_i-(w_c(K)+z(\bar H_i\cap Z_c))$ of $A_c$ for each, so that $A_c$
is the indicator of the uncovered offsets of $c$ (repeated clearings
are harmless and no array is reinitialised per earlier visit); then
build the indicator $B$ of $S_{c,H}$ from the $Q$ masks compatible with
$H$, deduplicating residues, and add the cyclic convolution
$(A_c\star B)(b)=\sum_yA_c(y)B(b-y)$ to the scores, which is exactly the
number of uncovered offsets of $c$ covered by $(H,b)$; finally release
$A_c$ and $B$. The replay enumerates $FQ$ masks, and
$FQ=\Os(|\mathcal H|Q)=\Os(\binom Mk)=\Os(2^M)$ because
$|\mathcal H|=\Os(1/P)$ and $Q=P\binom Mk$. The convolution of two
length-$p$ bit vectors is an exact product of two integers of $O(p\log p)$
bits after packing coefficients into $\lceil\log_2(p+1)\rceil$-bit slots,
computed in $\Os(p)$ time by a quasi-linear multiplication algorithm, and
$p\le2^M$. So one word costs $\Os(2^M+p)$ and the $|\mathcal C_k|\le2^M$
words cost $\Os(2^{2M})$ per visit. There are $F=\Os(2^{MJ})$ visits.
Live memory is $A_c$, $B$, the $p$ scores, the family $\mathcal H$ and the
list of visits, each $\Os(2^M)$ bits since $J<1$.
\end{proof}

\paragraph{The algorithm for one layer.}
Compute the quotas, the family $\mathcal H$ (Lemma~\ref{lem:halfcover})
and the visits $(H_i,b_i)_{i\le F}$ (Lemmas~\ref{lem:passes}
and~\ref{lem:replay}); compute the retained record counts of all common
shifts and apply the minimising shift (Lemma~\ref{lem:shift}); then for
each visit in turn run the regeneration of Lemma~\ref{lem:recursion} on
the shifted class and stop at the first compatible pair found. By
Lemma~\ref{lem:both} this finds a solution whenever one has a pivot word
in $\mathcal C_k$, and never reports a wrong one. The overall algorithm
runs Lemma~\ref{lem:few} or, in the many-sums branch, treats the $M+1$
layers in turn; by Lemma~\ref{lem:good} every pivot word is in some
$\mathcal C_k$, so a solution, if any, is found. The prime, the
catalogues and the arrays $\mathcal C_k$ are computed once.

\section{Exact matching with a common shift}\label{sec:match}

Throughout this section a layer $k$ of the reduction is fixed, with its
pivot block of size $M=\mu n+O(1)$, halves of size $a=M/2$, the quotas
$j_\pm$, the exterior partition of the remaining items into a $U$-side
and a $V$-side (each containing one dedicated block of size $M$), the
prime $p$, and the sequence of visits $(H_i,b_i)_{i=1}^{F}$ produced by
the greedy cover of Section~\ref{sec:reduction}; here $H_i$ is a half of
the pivot and $b_i\in\Zp$ the residue class chosen at that visit, and
$F=\Os(2^{MJ})$.

\paragraph{Records and keys.}
At a visit $(H,b)$ a \emph{$U$-record} consists of a signed vector on $H$
with exactly $j_+$ nonzero entries, a binary vector on $\bar H$, a
representative of the dedicated $U$-block, and a binary vector on the
ordinary $U$-items; its \emph{key} is $U\cdot z$. A \emph{$V$-record}
consists of a binary vector on $H$, a signed vector on $\bar H$ with
exactly $j_-$ nonzero entries, a representative of the dedicated
$V$-block and a binary vector on the ordinary $V$-items; its key is
$T-V\cdot z$. Every key is an integer of absolute value at most
$|T|+\sum_i|z_i|<2^{L+\log_2 n+1}$. A record is \emph{retained} at the
visit if its key is congruent to $b$ modulo $p$. Two records $U,V$ are
\emph{compatible} if $U+V\in\bits^n$; on the exterior this is automatic
because the two sides use disjoint items, and on the pivot it means that a
$+1$ meets a $0$ and a $-1$ meets a $1$. A compatible pair with a common
key $q$ satisfies $(U+V)\cdot z=q+(T-q)=T$.

\begin{lemma}[Exterior compression]\label{lem:compress}
Let $\mathcal C_\sigma$ be the catalogue of the dedicated block on side
$\sigma\in\{U,V\}$, holding one representative per distinct subset sum,
so $|\mathcal C_\sigma|\le D$. Replacing, in any solution $c^*\in\bits^n$
of $c^*\cdot z=T$, the assignment of each dedicated block by the
representative with the same sum yields a solution with the same pivot
word, the same exterior sums on both sides and hence the same keys. A
side with $b_\sigma$ exterior items has at most
$|\mathcal C_\sigma|\,2^{\,b_\sigma-M}\le D\,2^{\,b_\sigma-M}$ exterior
assignments.
\end{lemma}

\begin{proof}
The representative has the same sum on the same disjoint set of items, so
the total and every partial sum outside that block are unchanged. The
second claim counts the ordinary items freely and the block by its
catalogue.
\end{proof}

We stress what survives: not the original index set, but a solution with
the same pivot word and the same sums on the two dedicated blocks. A pivot
with weights $1,2,4,\dots,2^{M-1}$, all other weights zero and target
one has many solutions differing only on exterior zero positions, and
all of them map to the same compressed solution. This suffices for
Theorem~\ref{thm:main}.

\begin{lemma}[Exact compatibility circuit]\label{lem:circuit}
Let $0\le j\le a/2$ and $t=j/a$. There is a family $\mathcal B_j$ of
$2j$-subsets of a half, with $|\mathcal B_j|=\Os(2^{a(h(t)-2t)})$, such
that every $j$-subset lies in a member; fix an owner map sending each
$j$-subset to one member containing it. Let $P_j$ be the matrix with rows
indexed by binary vectors on the half, columns by signed vectors with
exactly $j$ nonzero entries, and entry $1$ when they are compatible.
Then $P_j=L_jR_j$ over $\mathbb Z$ with gates labelled by pairs (block,
inner gate), every row of $L_j$ has at most $2^{a(h(t)-2t)+2j(\ell+\varepsilon)+O(\log n)}$
nonzero entries, every column of $R_j$ at most
$2^{2j(r+\varepsilon)+O(\log n)}$, and the nonzero entries of a row or a
column are listed deterministically in that time, one entry at a time
from a state of polynomial size. The family, the owner map and the lists
are built in $\Os(2^{3a})$ time and $\Os(2^a)$ bits.
\end{lemma}

\begin{proof}
A uniformly random $2j$-subset contains a fixed $j$-subset with
probability $\binom{2j}{j}/\binom aj$, so greedy selection of the
$2j$-subset containing the most uncovered $j$-subsets, with deterministic
tie breaking, stops after $\Os(\binom aj/\binom{2j}j)=\Os(2^{a(h(t)-2t)})$
steps; it uses a $2^a$-bit array of uncovered sets and rescans all
candidates each step. For a block $b\in\mathcal B_j$ take the circuit of
Corollary~3.2 of \cite{li-ye} for $P_{2j,1/2}$ on the $2j$ positions of
$b$, with the pair $(\ell,r)$ of Lemma~\ref{lem:pair} and slack
$\varepsilon$. A signed column with support $S$ and owner $b\ni S$ is a
pattern on $b$ with exactly $j$ specified coordinates ($+1$ demands the
row bit $0$, $-1$ demands $1$) and is attached to the gates of $b$ only;
a binary row is attached to the gates of every block, through its
restriction to that block. For a row $w$ and a column $v$ with owner $b$,
the gates of other blocks contribute nothing, and the gates of $b$ sum to
$[\,w|_b$ compatible with $v|_b\,]$, which equals $[\,w$ compatible with
$v\,]$ because $v$ vanishes outside $b$. The degree bounds are
$|\mathcal B_j|$ times the row degree and once the column degree of the
block circuit, and the listing algorithms are those of Corollary~3.2
applied blockwise. Those algorithms are streaming: the circuit of
Corollary~3.2 is a tensor power of a fixed base circuit with padding and
a family of balancing permutations, each permutation determined by a set
of removal positions, and the enumerator keeps only the current
removal-position set and Cartesian-product counters over the tensor
factors, a state of polynomial size, so it emits the incidences of a row
or a column one at a time with their $O(n)$-bit coefficients and never
stores a list.
\end{proof}

With $U$ signed on $H$ and binary on $\bar H$ and $V$ the other way
round, compatibility on the pivot is the product of compatibility on the
two halves, so the compatibility matrix from $U$-records to $V$-records
is $P_{j_+}^{\mathsf T}\otimes P_{j_-}=FR$ with
$F=R_{j_+}^{\mathsf T}\otimes L_{j_-}$ and $R=L_{j_+}^{\mathsf T}\otimes R_{j_-}$;
gates are pairs $g=(g_+,g_-)$. A $U$-record has at most
$2^{\frac{\mu}{2}(r(t_+)+\ell(t_-))n+2\mu s\varepsilon n+O(\log n)}$
incident gates and a $V$-record at most
$2^{\frac{\mu}{2}(\ell(t_+)+r(t_-))n+2\mu s\varepsilon n+O(\log n)}$,
where $\ell(t)=h(t)-2t+2t\ell$ and $r(t)=2tr$ are the exponents per
half-coordinate.

\begin{lemma}[Exact count at one key]\label{lem:count}
Fix a visit and an exact key $q$. Let $A_g=\sum_{U}F_{Ug}$ over the
retained $U$-records with key $q$. For every retained $V$-record with
key $q$, $\sum_gA_gR_{gV}$ equals the number of retained $U$-records with
key $q$ that are compatible with $V$. In particular, for a fixed retained
$V$-record of key $q$, $\sum_gA_gR_{gV}>0$ if and only if some retained
$U$-record of key $q$ is compatible with that $V$; consequently a
compatible pair with common key $q$ exists among the retained records if
and only if at least one retained $V$-record of key $q$ yields a positive
sum.
\end{lemma}

\begin{proof}
$\sum_gA_gR_{gV}=\sum_U\sum_gF_{Ug}R_{gV}=\sum_U(FR)_{UV}$, and
$(FR)_{UV}\in\{0,1\}$ is the compatibility indicator.
\end{proof}

Partial sums over a subset of the gates carry no information, because the
circuit is signed; only the completed sum may be tested for positivity.
The completed sums are inspected for the retained $V$-records one after
another, and a positive value for a $V$ licenses one recovery pass that
tests the retained $U$-records with key $q$ against that $V$ directly;
one of them passes.

\paragraph{The common shift.}
For a visit $i$ and a side $\sigma$ let $\mathrm{hist}_{\sigma,i}\colon\Zp\to\mathbb N$
count the $\sigma$-records of visit $i$ by the residue of their key, and
let $W_\sigma=\sum_i\sum_y\mathrm{hist}_{\sigma,i}(y)$ be the total
number of $\sigma$-records over the layer, after exterior compression.
If every chosen class is replaced by $b_i+d$ for one $d\in\Zp$, the
number of retained $\sigma$-records over the layer becomes
\[
 N_\sigma(d)=\sum_{i=1}^{F}\mathrm{hist}_{\sigma,i}(b_i+d).
\]

\begin{lemma}[Common shift]\label{lem:shift}
Suppose the visits $(H_i,b_i)$ cover $\mathcal C_k\times\Zp$ in the sense
of Section~\ref{sec:reduction}: for every good pivot word $c$ and every
exterior offset $y\in\Zp$ there is an $i$ with $b_i-y\in S_{c,H_i}$.
Then:
\begin{enumerate}
\item[(i)] for every $d\in\Zp$ the shifted visits $(H_i,b_i+d)$ cover
 $\mathcal C_k\times\Zp$;
\item[(ii)] $\sum_{d\in\Zp}N_\sigma(d)=W_\sigma$ for each side;
\item[(iii)] a shift $d^*$ minimising
 $N_U(d)/W_U+N_V(d)/W_V$ (terms with $W_\sigma=0$ omitted) satisfies
 $N_\sigma(d^*)\le 2W_\sigma/p$ for both sides simultaneously;
\item[(iv)] all values $N_\sigma(d)$, $d\in\Zp$, are computed in
 $\Os(F(2^M+p))$ time and $\Os(2^M+p)$ bits.
\end{enumerate}
\end{lemma}

\begin{proof}
(i) Given $(c,y')$, apply the hypothesis to $(c,y'-d)$: some $i$ has
$b_i-(y'-d)=(b_i+d)-y'\in S_{c,H_i}$. The map $y'\mapsto y'-d$ is a
bijection of $\Zp$, which is why the same $d$ must be used at every
visit: the exterior offset of a solution is fixed across the layer, and
a visit-dependent shift would have to be matched against a different
$y$ at every visit.

(ii) A record of visit $i$ with key residue $y$ is retained under the
shifted class $b_i+d$ exactly when $d=y-b_i$, that is, for exactly one
$d$. Summing over records gives the identity.

(iii) By (ii) the average over $d\in\Zp$ of $N_\sigma(d)/W_\sigma$ is
$1/p$, so the minimum of the sum of the two (nonnegative) terms is at
most $2/p$, and each term at the minimiser is at most $2/p$.

(iv) $\mathrm{hist}_{\sigma,i}$ depends on $i$ only through $H_i$ and is
the cyclic convolution of four histograms: the signed vectors on the
signed half with exactly $j_\pm$ nonzero entries, by a dynamic program
over the $a$ positions with states (residue, number of nonzero entries
so far) and transitions $0,\pm z_j$; the binary vectors on the other
half and on the ordinary items, by a dynamic program over residues; the
dedicated block, by scanning its catalogue of at most $D\le 2^M$ sums;
and, on the $V$-side, the constant $T$ and the negation of all values.
Each dynamic program has $O(ap\,j_\pm)$ or $O(np)$ states, and the cyclic
convolutions of length $p$ cost $O(p^2)$ naively; since $p\le D\le 2^M$ this
is $\Os(2^{2M})$ per visit, within the budget $\Os(2^{(2+J)M})$ of the
filter construction. Exact packed-integer multiplication brings a
convolution to $\Os(p)$: the entries of the two length-$p$ histograms are
nonnegative integers at most $H$, where $H\le 2^{O(n)}$ counts
assignments, so each histogram is packed into one integer with slots of
$\lceil\log_2(pH^2+1)\rceil$ bits, a single multiplication yields the
acyclic convolution with no carry between slots, folding the slots modulo
$p$ yields the cyclic convolution, and quasi-linear multiplication of
integers with $O(p\,n)$ bits costs $\Os(p)$ bit operations and $\Os(p)$
writable bits. Accumulate $\mathrm{hist}_{\sigma,i}(b_i+d)$ into a
length-$p$ array for each side and release the temporary histograms
after each visit.
\end{proof}

The shift is thus selected from residue histograms, but only through the
retained record counts $N_\sigma(d)$. Histograms do not determine the
course of the regeneration below: on $[0,7]$ with $p=7$, $2B$ records at
key $0$ and $B$ records at each of the keys $0$ and $7$ have the same
histogram, while the first configuration needs three bisections and a
streamed singleton and the second needs one bisection. This is harmless,
because Lemma~\ref{lem:recursion} bounds every cost of a visit in terms
of its retained record count alone.

\begin{lemma}[Completeness and soundness of a layer]\label{lem:both}
Let the visits of a good layer cover $\mathcal C_k\times\Zp$ and let a
common shift be applied. If $c^*\in\bits^n$ is a solution whose pivot word
$c$ is good for the layer, then at some visit a retained $U$-record and a
retained $V$-record with the same key are compatible and sum to a
solution. Conversely, every compatible pair of retained records with a
common key sums to a solution.
\end{lemma}

\begin{proof}
Compress $c^*$ by Lemma~\ref{lem:compress}; the result $\tilde c$ is a
solution with pivot word $c$ and some exterior offset $y\in\Zp$ on the
$U$-side, fixed across the layer because the exterior partition is. The
cover applied to $(c,y)$ gives a visit $(H_i,b_i)$ with
$b_i-y\in S_{c,H_i}$: a mask $K$ with $|K|=k$ and $|K\cap H_i|=j_+$ whose
$U$-pivot residue is $b_i-y$. The $U$-record with signed part supported
on $K\cap H_i$, binary part on $\bar H_i$ supplying the difference from
$c$, and the $U$-exterior of $\tilde c$ therefore has key $\equiv b_i$
and is retained. The complementary $V$-record, with binary part on $H_i$,
signed part supported on $\bar H_i\setminus K$ (of size $j_-$) and the
$V$-exterior of $\tilde c$, satisfies $U+V=\tilde c$, hence
$T-V\cdot z=U\cdot z$: it has the same key, is retained, and is
compatible with $U$. By Lemma~\ref{lem:shift}(i) the same holds after
the shift. The converse is the identity $(U+V)\cdot z=T$ for compatible
records with a common key.
\end{proof}

\section{A four-list scan with bounded memory}\label{sec:scan}

Fix a visit and a side; write $w$ for the fraction of all items on that
side's exterior, so that $w=(1-\mu\mp\mu Cx)/2$ with $C=3+2r-2\ell$ by the
exterior split of Section~\ref{sec:reduction}, and write
$v=\mu(h(t)+t)/2$ for the exponent of the signed factor, where $t=t_\pm$
is the density of the signed half. The number of records of the side is
$\Os(2^{un})$ with $u=w+\mu/2+v$ before compression.

\begin{lemma}[Four lists]\label{lem:lists}
On every good layer, $0.3656<w<0.4225$, $v<0.114$, and consequently
$\mu<u/2$, $v<u/4$ and $u/4<\mu$. The records of a side are the
Cartesian product of four lists whose sizes have exponents at most
$\mu$, $u/2-\mu$, $u/4$, $u/4$ respectively, namely: the catalogue of the
dedicated block; $\lfloor n(u/2-\mu)\rfloor$ free binary positions; the
entire signed factor together with $\lfloor n(u/4-v)\rfloor$ free binary
positions; the remaining free binary positions. Each of the two half
products (lists $1\times2$ and $3\times4$) has size $\Os(2^{un/2})$, and
each stored list has exponent at most $\mu$.
\end{lemma}

\begin{proof}
Good layers have $|x|\le0.0675$, and $C<3.9705$ for the pair of Lemma~\ref{lem:pair},
so $\mu C|x|<0.05681$ and $w=(0.78805\mp\mu Cx)/2$ lies in the stated
range. The function $h(t)+t$ increases for $t<2/3$ and the largest signed
density is $t\le0.253+0.00112$; concavity gives
$h(0.25412)\le h(1/4)+0.00412\,h'(1/4)=h(1/4)+0.00412\log_23<0.8179$,
so $v\le0.105975\cdot1.0721<0.114$. Then $u/2\ge(0.3656+0.1059)/2>\mu$,
$3v<0.342<w+\mu/2$ gives $v<u/4$, and $u<0.4225+0.1060+0.114<4\mu$ gives
$u/4<\mu$. The free binary positions are the $\bar H$-half of the pivot
and the ordinary exterior items, $n(w-\mu/2)+O(1)$ in all, which is what
the three binary lists consume: $(u/2-\mu)+(u/4-v)+u/4=u-\mu-v=w-\mu/2$.
Rounding the three counts to integers changes list sizes by constant
factors; on the $V$-side the free half of the pivot is $H$ instead of
$\bar H$, and the same split applies. The product of lists $1$ and $2$ has size at most
$2^M\cdot2^{n(u/2-\mu)}=2^{un/2}$, and lists $3$ and $4$ give
$2^{vn+n(u/4-v)}\cdot2^{nu/4}=2^{un/2}$, up to polynomial factors.
\end{proof}

Only the nominal bound $D\le2^M$ enters the balance; if the actual
catalogue is smaller, the first half product is smaller and nothing else
changes. A record is stored as four list indices and reconstructed on
demand, so the lists are the only exponential storage of the scan.

\begin{lemma}[Output-sensitive interval scan]\label{lem:scan}
Let $L_1,\dots,L_4$ be lists of integers, $p$ a modulus, $b\in\Zp$ and
$l\le h$ integers. All quadruples with $x_1+x_2+x_3+x_4\equiv b\pmod p$
and $l\le x_1+x_2+x_3+x_4\le h$ can be emitted, each exactly once and
duplicates included, in time $\Os(|L_1||L_2|+|L_3||L_4|+K)$ for $K$ emitted
quadruples, using the four lists, one pointer per element of $L_1$ and
of $L_3$, and two heaps over these pointers. The quadruples are emitted
sequentially, and stopping after an output prefix of length $K'$ costs
the same bound with $K'$ in place of $K$.
\end{lemma}

\begin{proof}
Write $X=x_1+x_2$ and $Z=b-x_3-x_4$; the constraints read $Z\equiv X$ and
$X+b-h\le Z\le X+b-l$. Order integers by $(z\bmod p,\,z)$ with residues in
$\{0,\dots,p-1\}$. Sort $L_2$ in this order. For a fixed $x_1$ with
residue $\rho$, the values $x_1+x_2$ taken in the sorted order of $L_2$
have residues $\rho+(x_2\bmod p)$ reduced modulo $p$, so the row
$x_1+L_2$ in the $(\,\cdot\bmod p,\,\cdot\,)$ order is the sorted $L_2$
rotated: the residue groups of $L_2$ with residue at least $p-\rho$ come
first, then the others, each group in its original order. A row is thus
traversed with one pointer, after locating the rotation point by binary
search. A min-heap of the $|L_1|$ row heads produces the stream of all
$X$ in nondecreasing $(X\bmod p,X)$ order, each $X$ once. The same
construction with $L_3$ replaced by $b-L_3$ and $L_4$ by $-L_4$ produces
the $Z$ stream, and we keep its heap of row heads without consuming it.

For the current $X$ with residue $\rho_X$, the eligible $Z$ form the
lexicographic window $[\lambda,\upsilon]$ with $\lambda=(\rho_X,X+b-h)$
and $\upsilon=(\rho_X,X+b-l)$. As $X$ advances, $\lambda$ is nondecreasing.
Permanently advance the minimum row head while it is below $\lambda$:
such a record can never be eligible again, each advance consumes a
distinct element of $L_3\times L_4$, and the heap is repaired in
$O(\log|L_3|)$ steps. Afterwards every row head, hence every unconsumed
record, is at least $\lambda$. To report, traverse the heap array from
its root; at a node whose head exceeds $\upsilon$ prune the whole subtree,
because descendants are at least their ancestors. At a node whose head is
at most $\upsilon$, the head is in the window, so its residue is $\rho_X$;
emit it and walk the row forward with a temporary pointer while the
entries stay at most $\upsilon$, then continue with both children. Every
visited node either emits at least one record or is a child of such a
node or the root, so the traversal for one $X$ costs $O(1+K_X)$, and the
row walks cost $O(K_X)$ beyond the emitted records. The heap is left
intact for the next $X$. Summing, the cost is
\[
 O\bigl((|L_1||L_2|+|L_3||L_4|+K)\,[1+\log\max\{|L_1|,|L_3|\}]\bigr)
\]
comparisons and list operations, since the two heaps have $|L_1|$ and
$|L_3|$ entries, plus the sorting of the lists; key comparisons and the
arithmetic on values of $O(L+\log n)$ bits contribute polynomial
factors, so the time is $\Os(|L_1||L_2|+|L_3||L_4|+K)$ as claimed. The
traversal produces the output records sequentially, so stopping after
$K'$ emitted quadruples costs the same bound with $K'$ in place of $K$.
No record is retained beyond the lists, the pointers and the heaps.
\end{proof}

The scan emits records with their list indices; the exact key and the
full assignment are recomputed from the indices in polynomial time. For
the $V$-side the lists hold the negated values with $T$ added to one of
them, so that keys are $T-V\cdot z$.

\begin{lemma}[Bounded-buffer regeneration]\label{lem:recursion}
Fix a visit after the common shift, with $N$ retained records over both
sides, and an integer buffer capacity $B$. The procedure
$\mathrm{Visit}(I)$ on an integer interval $I$ of keys is: scan both
sides for retained records with key in $I$, buffering them, and stop as
soon as a $(B+1)$-st record appears; if no overflow occurred, sort the
buffer by key, process each key group by Lemma~\ref{lem:count}, release
the buffer and return; on overflow release the buffer and, if $|I|>1$,
call $\mathrm{Visit}$ on the two halves of $I$ in order; if $|I|=1$,
stream the $U$-records with that key into the gate table, then stream the
$V$-records against it, and on a positive count rescan the $U$-records
once for a witness. Started on an interval containing all keys, the
procedure processes every exact key with all its retained records
together, its scans cost
\[
 \Os\bigl((1+N/B)\,2^{An/2}+N\bigr),\qquad A=\max(u_+,u_-),
\]
and besides the lists it keeps at most $B+1$ buffered records, one gate
table, and a stack of $O(L+\log n)$ intervals.
\end{lemma}

\begin{proof}
Correctness: the intervals at one depth of the recursion are disjoint and
partition the parent, so the records with a given key $q$ all reach the
same leaf, which is either a finished interval (at most $B$ records,
sorted into key groups) or the singleton $\{q\}$; in the streamed case
Lemma~\ref{lem:count} applies verbatim to the table built from the
$U$-stream, since the table only accumulates $A_g$.

Cost: an interval is bisected only if it contains at least $B+1$ retained
records, and bisected intervals at one depth are disjoint, so at most
$\lfloor N/(B+1)\rfloor$ intervals are bisected per depth, and the number
of intervals visited at the next depth is at most twice that. The initial
interval has length at most $2^{L+\log_2n+2}$, so the depth is
$O(L+\log n)$, and the total number of visited intervals is
$O((L+\log n)(1+N/B))$. Each visit performs two scans whose setup is
$\Os(2^{An/2})$ by Lemmas~\ref{lem:lists} and~\ref{lem:scan}, and emits
at most $\min(B+1,\text{records in }I)$ records in total, at the cost of
setup plus the emitted records even when a scan is stopped at the
$(B+1)$-st record, by the early-stop clause of Lemma~\ref{lem:scan}; at
one depth the emitted records number at most $N$. An oversized singleton
performs at most three further scans and emits each of its records at
most three times; there are at most $N/(B+1)$ such singletons. A finished
interval with $k_I\le B$ records is sorted in $\Os(k_I+1)$; finished
intervals are disjoint in key space, so $\sum_Ik_I\le N$ and the sorting
costs $\Os(N)$ in all, while the $\Os(1)$ overhead of an empty interval
is covered by its scan setup. The recovery pass of a key, whether the
direct test in a finished interval or the rescan of an oversized
singleton, is performed only after a positive count, and the algorithm
halts as soon as a witness is found. Incidence work at the leaves is
accounted for separately in Section~\ref{sec:cost}. Memory: a buffer is
released before its children are visited, a table is cleared after its
key, and only the current interval's buffer or table is live; the gate
table has at most as many entries as the lifted circuit has middle-gate
labels, a number bounded in Section~\ref{sec:cost} independently of the
number of $U$-records.
\end{proof}

\begin{proposition}[Retained counts and the scan exponents]\label{prop:exponents}
Write $t_\pm=s\pm x$, $h_\pm=h(t_\pm)$, $h_k=h(1/2+x)$, $J=h_k-(h_++h_-)/2$
and
\[
 u_\pm=\tfrac12+\tfrac{\mu}{2}\bigl(h_\pm+t_\pm\mp Cx\bigr),\qquad
 C=3+2r-2\ell .
\]
After the common shift of Lemma~\ref{lem:shift}, the retained records of
a layer number $\Os(2^{(u_\pm+\mu(J-1))n})$ on the $U$- and $V$-side
respectively. With $B=\lceil2^{mn}\rceil$, the scans of all visits of the
layer cost $\Os(2^{(\mu J+A/2)n}+2^{(\mu J+3A/2-\mu-m)n})$, and the total
incidence work is $\Os(2^{(I+2\mu s\varepsilon)n})$ with
\begin{align*}
 I&=u_++\mu(J-1)+\tfrac{\mu}{2}\bigl(r(t_+)+\ell(t_-)\bigr)\\
  &=u_-+\mu(J-1)+\tfrac{\mu}{2}\bigl(\ell(t_+)+r(t_-)\bigr)\\
  &=\tfrac12+\mu(h_k-1-2s\xi).
\end{align*}
\end{proposition}

\begin{proof}
A side has $2^{a}\binom a{j_\pm}2^{j_\pm}$ pivot patterns and, by
Lemma~\ref{lem:compress}, at most $D\,2^{wn-M}$ exterior assignments, so
$W_\sigma\le F\cdot2^{u_\sigma n}D/2^M$ up to polynomial factors, with
$F=\Os(2^{MJ})$ visits. Lemma~\ref{lem:shift}(iii) gives
$N_\sigma(d^*)\le2W_\sigma/p$, and $D/p\le2(M+1)+O(1)$ because
$p\ge P_0=\lfloor D/(2(M+1))\rfloor$. Hence
$N_\sigma(d^*)=\Os(2^{u_\sigma n+MJ-M})=\Os(2^{(u_\sigma+\mu(J-1))n})$.
The scan bound of Lemma~\ref{lem:recursion} is linear in the retained
count of the visit, so summing over the visits gives
$F\cdot2^{An/2}=2^{(\mu J+A/2)n}$ for the initial scans and
$2^{An/2}\cdot N_\sigma(d^*)/B\le2^{(A/2+A+\mu(J-1)-m)n}$ for the repeated
scans, using $u_\sigma\le A$; the $N$ term is dominated by incidence work.
Incidence work is at most the retained count times the degree bound
after Lemma~\ref{lem:circuit}, which gives the first two expressions for
$I$ with the stated slack. Their equality is the choice of $C$: the
difference $u_+-u_-$ equals $\frac{\mu}{2}(h_+-h_-+2x-2Cx)$, while the
difference of the degree exponents equals
$\frac{\mu}{2}(h_+-h_--4x+4x(\ell-r))$, and these agree exactly when
$C=3+2r-2\ell$. Substituting $u_+$ and $r(t_+)+\ell(t_-)=h_-+2t_+r-2t_-+2t_-\ell$
and using $h_++h_--2\bar h=0$, the $x$-linear terms cancel and the
constant terms give $-s(1-2\ell-2r)=-4s\xi$, whence the closed form.
\end{proof}

Section~\ref{sec:cost} evaluates these exponents with exact rational
bounds over both density intervals and adds the fixed circuit slack.

\section{Complexity analysis}\label{sec:cost}

\begin{table*}[t]
\centering\small
\caption{Certified upper bounds on the exponents, before circuit slack.
The inner stratum is $|x|\le0.00112$ with $s=0.253$, the outer stratum
$0.00112<|x|\le0.0675$ with $s=0.1676$.}
\label{tab:cost}
\begin{tabular}{@{}llll@{}}
\toprule
Resource & Exponent & Inner & Outer\\
\midrule
Joint incidences & $I$ & $0.499997774254$ & $0.499997758414$\\
Repeated scans & $\mu J+3A/2-\mu-m$ & $0.499990050016$ & $0.499967464828$\\
Filter construction & $\mu(2+J)$ & $0.462899370028$ & $0.499938924890$\\
Initial scans & $\mu J+A/2$ & $0.345726263357$ & $0.370411771536$\\
One-key gate table & $\mu(\bar h+2s\ell)$ & $0.173739687399$ & $0.138751791387$\\
Records of the larger side & $A$ & $0.613453786659$ & $0.588879996909$\\
\bottomrule
\end{tabular}
\end{table*}

\paragraph{Parameters.}
$\mu=0.21195$, $\delta=0.01315$, buffer exponent $m=0.24724$,
$B=\lceil2^{mn}\rceil$, the pair $(\ell,r)$ of Lemma~\ref{lem:pair} with
$\xi=(1/2-\ell-r)/2$ and $C=3+2r-2\ell$, circuit slack $\varepsilon=10^{-9}$
per circuit coordinate, and the density schedule
\[
 s=\begin{cases}0.253&|x|\le0.00112,\\0.1676&0.00112<|x|\le0.0675,\end{cases}
 \qquad x=\frac kM-\frac12 .
\]
Write $t_\pm=s\pm x$, $h_\pm=h(t_\pm)$, $\bar h=(h_++h_-)/2$,
$h_k=h(1/2+x)$, $J=h_k-\bar h$, $u_\pm=\frac12+\frac\mu2(h_\pm+t_\pm\mp Cx)$,
$A=\max(u_+,u_-)$, and $\tau_*=\frac12-\frac1{450000}$, $\sigma_*=0.24725$.
The exponents below are per $n$; $\Os$ hides factors polynomial in
$n$ and $L$, which are $2^{o(n)}$ because $L=2^{o(n)}$. Rounding the
quotas $j_\pm$ and the list sizes to integers changes every logarithm
by $O(1)$, as the densities stay in a compact subinterval of $(0,1)$.

\begin{lemma}[Layer radius]\label{lem:radius}
For large $n$, every good layer has $|x|\le0.0675$, and then
$0.1001\le t_\pm\le0.25412$.
\end{lemma}

\begin{proof}
A good layer has $\binom Mk\ge D/(M+1)>2^{(1-\delta)M}/(M+1)$, so
$h(k/M)\ge1-\delta-O(\log M/M)$. Rational entropy bounds give
$h(0.5675)\le0.9868133<0.98685=1-\delta$, so $|x|<0.0675$ for large $M$.
The bounds on $t_\pm$ follow from the schedule.
\end{proof}

\paragraph{Time.}
By Lemma~\ref{lem:halfcover}, Lemma~\ref{lem:replay} and
Lemma~\ref{lem:shift}(iv), building the filters of a layer costs
$\Os(2^{\mu(2+J)n})$. By Proposition~\ref{prop:exponents}, the scans cost
$\Os(2^{(\mu J+A/2)n}+2^{(\mu J+3A/2-\mu-m)n})$ and the incidence work
$\Os(2^{(I+2\mu s\varepsilon)n})$ with $I=\frac12+\mu(h_k-1-2s\xi)$.
Table~\ref{tab:cost} lists rigorous upper bounds on the suprema of these
exponents over each density stratum, each rounded up in the last digit.
All are strict upper bounds on the true suprema obtained from an
enclosure of width below $10^{-13}$, with the exception of the first row
of the inner stratum, whose supremum is attained at $x=0$ and equals
$\frac12-2\mu s\xi$ exactly.

The few-sums branch of Lemma~\ref{lem:few} has time exponent
$\frac12-2\mu\delta=0.494425715$ and space exponent
$\frac14-\mu\delta=0.2472128575$. Preprocessing (catalogues, the prime,
the arrays $\mathcal C_k$, the support covers of Lemma~\ref{lem:circuit}
at $\Os(2^{3a})=\Os(2^{0.318n})$) is dominated.

\paragraph{Circuit slack.}
Corollary~3.2 of \cite{li-ye} is invoked once with $\varepsilon=10^{-9}$.
A record of a side has at most $2(j_++j_-)=2Ms+O(1)$ specified
coordinates over its two support blocks, so its degree exceeds the bound
of Lemma~\ref{lem:circuit} by at most the factor $2^{2Ms\varepsilon+O(1)}$,
and the incidence exponent increases by at most
$2\mu s\varepsilon\le2\cdot0.21195\cdot0.253\cdot10^{-9}<1.0725\cdot10^{-10}$.
The incidence maximum thus becomes at most $0.4999977743611<\tau_*$,
leaving a margin above $3.416\cdot10^{-9}$ in the exponent, which
absorbs the polynomial factors of $\Os$ for large $n$. The scan and
filter exponents do not depend on the circuit; they are below $\tau_*$ by
at least $7.7\cdot10^{-6}$.

\paragraph{Space.}
The buffer holds $B+1$ records of polynomially many bits: exponent
$m=0.24724$. Each stored list has exponent at most $\mu=0.21195$
(Lemma~\ref{lem:lists}). The one-key gate table is keyed by the
middle-gate labels of the lifted circuit. A $U$-record is signed on one
half and binary on the other, so its incidences are column-side in one
block circuit and row-side in the other, and the labels it can touch are
bounded by the total number of middle-gate labels rather than by
row-side edges alone. Fix the circuit slack $\varepsilon>0$ and the even
base size $k_0$ of \cite[Cor.~3.2]{li-ye}, chosen with
$h(1/k_0)\le\varepsilon/4$, and let $C_0$ be the fixed base circuit for
$P_{k_0,1/2}$. Before hardcoding $C_0$, delete every middle gate of $C_0$
without a nonzero row-side incidence; the computed matrix and the degree
bounds are unchanged. Since $C_0$ has $2^{k_0}$ binary rows,
$G_0:=|\mathrm{Mid}(C_0)|\le 2^{k_0}\deg_L(C_0)\le 2^{(1+\ell+\varepsilon/4)k_0}$.
For a support block of $m_0=2j$ coordinates put $d=\lceil m_0/k_0\rceil$.
The circuit of Corollary~3.2 is the $d$-th tensor power of $C_0$ with
padding and a family of balancing permutations indexed by at most
$\binom{k_0d}{d}$ removal-position sets, and its middle gates are pairs
(gate of $C_0^{\otimes d}$, permutation), so every middle-gate label is
one of at most
\[
 G_0^d\binom{k_0d}{d}\le 2^{(1+\ell+\varepsilon/4+h(1/k_0))k_0d}
 \le 2^{(1+\ell+\varepsilon)m_0+O(1)}
\]
possibilities, by $\binom{k_0d}{d}\le 2^{h(1/k_0)k_0d}$ and
$k_0d=m_0+O(1)$. This count covers the labels met in column-side and in
row-side enumeration alike, whether or not restriction leaves some labels
unused. With the two support covers, the table therefore holds at most
$|\mathcal B_{j_+}|\,|\mathcal B_{j_-}|\,2^{2(j_++j_-)(1+\ell+\varepsilon)+O(1)}$
entries, of exponent $\mu(\bar h+2s\ell)+2\mu s\varepsilon<0.17374$ as
in Table~\ref{tab:cost}. A cruder bound that does not look inside the
construction gives the same conclusion: counting on the signed half all
column incidences, at most $\binom{2j}{j}2^j\cdot2^{2j(r+\varepsilon)}\le
2^{3j+2j(r+\varepsilon)}$, exceeds the row-side count $2^{2j(1+\ell+\varepsilon)}$
by the exponent $2j(\tfrac12+r-\ell)$, that is by at most
$\mu t_+(\tfrac12+r-\ell)<0.25412\,\mu<0.05387$ per $n$, and the table
exponent stays below $0.22761<0.24724$. Every coefficient of the circuits
of Corollary~3.2 is a product of $O(n)$ integers of the fixed base
circuit, and an accumulated value $A_g$ is a sum of at most $2^{O(n)}$ of
them, so coefficients, counts and gate labels have polynomially many
bits and all arithmetic on them is a polynomial factor. The table is a deterministic sparse dictionary, for
instance a balanced search tree keyed by the gate label, so its space is
proportional to the number of gates touched and clearing it costs no
more than filling it. The filter construction uses $\Os(2^M)$ bits (Lemma~\ref{lem:replay}), the
catalogues $\Os(2^M)$, the recursion stack $O(L+\log n)$ words, and the
few-sums branch $0.2472128575$. Hence the peak exponent is
$m=0.24724<\sigma_*$, and the gap absorbs the polynomial factors.

\begin{proof}[Proof of Theorem~\ref{thm:main}]
If $D\le\lceil2^{(1-\delta)M}\rceil$, Lemma~\ref{lem:few} applies within
the bounds. Otherwise run the layer algorithm of
Section~\ref{sec:reduction} for the $M+1$ layers. Soundness: a reported
assignment is a compatible pair of retained records with a common key
(Lemma~\ref{lem:count} and the direct recovery test), hence a solution by
Lemma~\ref{lem:both}; the expansion of the dedicated-block
representatives is checked against $T$. Completeness: a solution has a
pivot word $c$, which lies in $\mathcal C_k$ for some layer
(Lemma~\ref{lem:good}); the visits of that layer cover
$\mathcal C_k\times\Zp$ before and after the common shift
(Lemmas~\ref{lem:passes} and~\ref{lem:shift}), so Lemma~\ref{lem:both}
yields a visit with a compatible retained pair of equal key, which the
regeneration of Lemma~\ref{lem:recursion} processes together and
Lemma~\ref{lem:count} detects. Time: per layer, the sum of the filter,
scan and incidence costs, all of exponent at most
$0.499997774362<\tau_*$ after slack, times polynomial factors; there are
$M+1$ layers. Space: the maximum of the buffer, the lists, the gate
table, the filter arrays and the stack, of exponent $0.24724<\sigma_*$.
For large $n$ the polynomial factors fit the gaps, and small $n$ are
handled by exhaustive search.
\end{proof}

\paragraph{Reproducibility.}
The script \texttt{p6\_resource\_certificate.py} of the verification
package encloses every supremum of Table~\ref{tab:cost} by branch and
bound on $x$ with the Taylor bound
$f(x)\le f(c)+f'(c)(x-c)+\tfrac12K_2(x-c)^2$ on each subinterval, where
$K_2$ bounds $f''$ through $h''(t)=-1/(t(1-t)\ln2)$, all in exact rational
arithmetic with directed rounding; it also checks Lemma~\ref{lem:radius},
the ranges of Lemma~\ref{lem:lists}, and the final comparisons with
$\tau_*$ and $\sigma_*$.

\bibliographystyle{siamplain}
\bibliography{references}
\end{document}